\documentclass[journal=jacsat,manuscript=article]{achemso}

\usepackage[dvipsnames,table]{xcolor}
\usepackage[version=3]{mhchem}
\usepackage{miller}
\usepackage{subcaption}
\usepackage{multirow}
\usepackage{color}
\usepackage{textgreek}

\usepackage{amsmath,amssymb}
\usepackage{pdfpages}
\graphicspath{{figs/}}

\usepackage[font=small]{caption}

\usepackage[%
  breaklinks,
  bookmarks = false,
  pdfpagemode   = UseNone,
  pdfstartview  = FitH,
  pdfstartpage  = 1,
  colorlinks    = true,
]{hyperref}

\newcommand\myshade{85}
\colorlet{mylinkcolor}{blue}
\colorlet{myurlcolor}{blue}
\colorlet{mycitecolor}{blue}

\hypersetup{
  linkcolor  = mylinkcolor!\myshade!blue,
  citecolor  = mycitecolor!\myshade!blue,
  urlcolor   = myurlcolor!\myshade!blue,
  colorlinks = true,
}



\author{Moin Uddin Maruf}
\affiliation{Department of Mechanical and Aerospace Engineering, Texas Tech University, Lubbock, Texas 79409, USA}
\author{Sungmin Kim}
\affiliation{Material Technology Team, Semiconductor R\&D Center, Samsung Electronics, Suwon 16678, Republic of Korea}
\author{Zeeshan Ahmad}
\affiliation{Department of Mechanical and Aerospace Engineering, Texas Tech University, Lubbock, Texas 79409, USA}
\email{zeeahmad@ttu.edu}


\title{Learning Transition States and Reaction Barriers Efficiently through Uncertainty-Driven Dynamics with Machine Learning Interatomic Potentials}

\begin{document}

\maketitle

\begin{abstract}

Transition states and reaction barriers govern the rates of chemical transformations, yet they remain among the most difficult features of the potential energy surface (PES) for machine learning interatomic potentials (MLIPs) to reproduce. MLIPs are typically trained on near-equilibrium configurations and therefore tend to underestimate the energies of the distorted, bond-breaking and bond-forming structures that control reactivity. Here, we show that uncertainty-driven dynamics for active learning (UDD-AL), which biases molecular dynamics toward configurations on which an ensemble of MLIPs disagrees, efficiently generates the training data needed to describe transition states accurately. For Li$^+$ migration in the solid electrolyte \ce{Li3OCl}, MLIPs trained on \textit{ab initio} molecular dynamics (AIMD) data at 300 and 500~K severely underestimate the migration barrier and recover it only when trained on 700~K data. In contrast, UDD-AL samples the relevant high-energy configurations even at 300~K, reducing the error in the barrier relative to density functional theory from 53.8\% to 2.6\% and improving the predicted transition-state geometry. Selecting uncertain structures that are also structurally diverse, through farthest point sampling, further reduces the number of active learning iterations required to reach this accuracy. For the deprotonation of the corrosion inhibitor benzotriazole (BTAH) on Cu\hkl(111), which couples proton transfer with Cu--N bond formation and molecular reorientation, the uncertainty bias alone is insufficient. Seeding the biased dynamics from images linearly interpolated between the reactant and product instead reproduces the deprotonation barrier to within 0.05~eV, using fewer training structures and iterations than the unguided scheme. The improved prediction of the PES manifests in better tracking of dynamics, as shown by the values of energy and force violations compared to AIMD. These results show that UDD-AL mitigates the systematic softening of MLIPs and provides a data-efficient route to modeling reaction pathways and PES away from equilibrium.

\end{abstract}

\section{Introduction}
Transition states and the energy barriers that separate reactants from products determine the rates of chemical reactions, the mobility of ions in solids, and the outcome of surface processes. Predicting them from first principles requires an accurate description of the potential energy surface (PES) far from equilibrium, where bonds are stretched, broken, or formed. Machine learning interatomic potentials (MLIPs), now realized in a variety of architectures\cite{BehlerParrinello2007,behler2021hdnnps,gap2023,schuttSchNetContinuousfilterConvolutional2017,batznerE3equivariantGraphNeural2022,batatiaMACEHigherOrder2022,xieCrystalGraphConvolutional2018,drautzAtomicClusterExpansion2019,chenGraphNetworksUniversal2019,chengCartesianAtomicCluster2024}, can reproduce \textit{ab initio} PESs at a cost approaching that of empirical force fields\cite{zuo2020performance}, enabling nanosecond-long simulations of tens of thousands of atoms\cite{musaelianLearningLocalEquivariant2023}. Advances in MLIP architectures have steadily reduced energy and force errors on benchmark datasets\cite{riebesellFrameworkEvaluateMachine2025}. However, the practical reliability of an MLIP is ultimately limited by the quality of its training data. These data are most commonly generated with density functional theory (DFT), through geometry relaxations and \textit{ab initio} molecular dynamics (AIMD) simulations\cite{marufLearningLongRangeInteractions2025,koFourthgenerationHighdimensionalNeural2021a,barros-luqueOpenMaterials20242026,jainCommentaryMaterialsProject2013}. Both approaches tend to sample similar, near-equilibrium configurations, producing datasets that lack diversity and transfer poorly to the bond-breaking and bond-forming events central to chemical reactivity. For example, universal MLIPs trained predominantly on near-equilibrium structures underestimate the curvature of the PES, a phenomenon known as systematic softening\cite{dengSystematicSofteningUniversal2025}. Because transition states lie precisely in the regions that such datasets sample poorly, softening translates directly into underestimated reaction barriers.

Active learning (AL), in which configurations are iteratively selected for DFT labeling, is a powerful strategy for building training sets that are both compact and representative\cite{kulichenkoDataGenerationMachine2024}. A common selection criterion is the uncertainty of the model prediction, which is low for configurations that resemble the training data and high for configurations that the model has not learned. The most widely adopted uncertainty estimator is \emph{query-by-committee} (QBC), in which an ensemble of independently initialized potentials is trained on the same data and the spread of their predictions for a new configuration serves as a proxy for the model error\cite{Seung1992QBC}. \citet{Schran2020Committee} showed that committee neural network potentials not only outperform their individual members but also provide a disagreement signal that correlates with the true error, enabling both on-the-fly expansion of the training set and error monitoring during production simulations; their subsequent automated framework extended this approach to a range of complex aqueous and solid--liquid systems with essentially no user-tuned hyperparameters\cite{Schran2021PNAS}. Zhang and co-workers introduced the Deep Potential Generator (DP-GEN), which uses the maximum deviation of the atomic forces across a committee as an error indicator in a concurrent learning loop that has become a \emph{de facto} standard in the DeePMD ecosystem\cite{zhangActiveLearningUniformly2019,Zhang2020DPGEN}. Single-model uncertainty estimators, including evidential deep learning\cite{Xu2025}, and last-layer prediction rigidities~\cite{bigiPredictionRigidityFormalism2024}, as well as multi-head committees built on foundation models\cite{Beck2025MultiHead} and shallow ensembles\cite{KellnerCeriotti2024}, have since been proposed to reduce the cost of training multiple models while preserving calibration.

These QBC-based AL workflows share a common weakness: they rely on unbiased molecular dynamics (MD) to encounter uncertain configurations by chance. On rugged energy landscapes with high barriers, the dynamics remain trapped in familiar basins, and uncertain configurations are encountered only rarely. Raising the temperature partially alleviates this problem but also samples unphysical high-energy structures that needlessly enlarge the dataset\cite{kulichenkoUncertaintydrivenDynamicsActive2023}. A natural remedy is to borrow ideas from enhanced-sampling techniques developed for free-energy calculations. Metadynamics, introduced by \citet{LaioParrinello2002}, deposits a history-dependent Gaussian bias along pre-selected collective variables (CVs) to discourage the system from revisiting previously sampled states. Well-tempered metadynamics\cite{Barducci2008}, variationally enhanced sampling\cite{ValssonParrinello2014}, and on-the-fly probability enhanced sampling\cite{Invernizzi2020OPES} extend this formalism to improve convergence and, in some cases, reduce the reliance on a pre-chosen CV. In the context of MLIPs, \citet{SchwalbeKoda2021Adversarial} proposed adversarial attacks, in which automatic differentiation is used to displace atomic coordinates in the direction that maximizes the committee uncertainty while constraining the thermodynamic likelihood, a gradient-based biasing strategy that bypasses MD altogether. \citet{Imbalzano2021} similarly biased MD trajectories using the variance of a committee of Gaussian approximation potentials (GAP) to explore rare configurations.

Uncertainty-driven dynamics for active learning (UDD-AL), introduced by \citet{kulichenkoUncertaintydrivenDynamicsActive2023}, generalizes these ideas into a fully dynamical, CV-free framework. UDD-AL adds to the physical PES a bias potential, $E_{\text{bias}}$, that decreases monotonically with the committee uncertainty, so that regions of configuration space poorly represented in the current training data become energetically favorable. The MD trajectory is thus drawn toward high-uncertainty structures without defining CVs \textit{a priori} or artificially raising the temperature. For the conformational sampling of glycine, UDD-AL reached chemically relevant rare events orders of magnitude faster than conventional MD-based AL while producing smaller and more diverse datasets, and in acetylacetone it promoted intramolecular proton transfer at 350~K, where unbiased MD showed none\cite{kulichenkoUncertaintydrivenDynamicsActive2023}. The method has since been extended to evidential deep learning uncertainties\cite{Xu2025} and integrated into foundation-model workflows\cite{Beck2025MultiHead}. In the original study, however, the proton-transfer barrier served only to set the bias magnitude, and the performance of UDD was judged by sampling statistics, such as the number of transfer events, rather than by the accuracy of a trained MLIP at the transition state. To our knowledge, whether uncertainty-driven sampling yields MLIPs that reproduce the transition states and barriers of chemical reactions and ion migration with quantitative accuracy has not been systematically assessed.

Uncertainty alone is, moreover, an imperfect criterion for selecting training data: it correlates only approximately with the true error, can saturate for out-of-distribution structures, and tends to oversample narrow failure modes\cite{Kahle2022,CarreteNIPS2023,UQ_misspecified2025}. Diversity-based selection complements uncertainty by ensuring that the selected structures span the space of structural descriptors used by the MLIP. Farthest point sampling (FPS)\cite{Eldar1994FPS}, applied to smooth overlap of atomic positions (SOAP)\cite{bartokRepresentingChemicalEnvironments2013} or learned neural-network descriptors, is widely used to select diverse training structures for molecular and materials datasets\cite{Deringer2021,Climaco2023FillDistance,FPS_small_chem2025}. FPS greedily adds the candidate that is farthest from all previously selected structures; for any metric distance, this guarantees that every candidate lies within twice the optimal covering radius of the selected subset\cite{Gonzalez1985,Hochbaum1985}.

In this work, we combine UDD-AL with FPS to train MLIPs that accurately describe transition states and reaction barriers, and we evaluate the MLIPs directly on these quantities rather than on energy and force errors alone.
Transition-state structures and the configurations along a reaction pathway place the most stringent demands on MLIP extrapolation, because they lie far from the near-equilibrium configurations that dominate conventional training sets and are rarely visited by AIMD. In our workflow, UDD-AL biases MD trajectories toward regions of high committee uncertainty, and FPS then selects a structurally diverse subset of the uncertain configurations for DFT labeling. We apply this scheme to two chemically distinct processes, Li$^+$ migration in the antiperovskite solid electrolyte \ce{Li3OCl} and the deprotonation of the corrosion inhibitor benzotriazole (BTAH) on Cu\hkl(111), and we benchmark the resulting MLIPs against DFT using nudged elastic band (NEB) calculations. For \ce{Li3OCl}, UDD-AL reproduces the DFT migration barrier within two AL iterations, clearly outperforming MLIPs trained on an equal amount of data from continued AIMD trajectories, and FPS-based selection reaches this accuracy in fewer iterations than selection by uncertainty alone. For BTAH, whose deprotonation couples proton transfer with Cu--N bond formation and molecular reorientation, the uncertainty bias alone fails to sample the transition region. Such concerted rearrangements open many directions of high uncertainty in configuration space, and the bias carries no information about which of them leads along the reaction coordinate. As a result, the biased dynamics generates energetically and structurally diverse configurations but rarely visits the narrow region around the transition state, and the resulting MLIPs distribute accuracy unevenly along the pathway and underestimate the barrier even after five AL iterations. We therefore introduce guided UDD-AL, in which the biased MD trajectories are initiated from images linearly interpolated between the reactant and product, and show that this minimal guidance enables efficient exploration of the PES along the reaction pathway. Compared with MLIPs trained on the same amount of AIMD data, UDD-AL-trained MLIPs reduce the error in the barrier relative to DFT from 53.8\% to 2.6\% at 300~K and from 43.6\% to 2.6\% at 500~K for Li$^+$ migration, and from 66.7\% to 23.8\% for BTAH deprotonation. In 1~ps MD simulations, UDD-AL-trained MLIPs also show smaller energy and force violations relative to AIMD. Together, these results establish UDD-AL, combined with diversity-based selection and minimal guidance toward the reaction coordinate, as a data-efficient route to modeling reaction pathways that are otherwise inaccessible to MLIPs trained through conventional AIMD-based sampling.

\section{Methods}

\subsection{Machine learning interatomic potentials}

We used two MLIP architectures: NequIP\cite{batznerE3equivariantGraphNeural2022}, an E(3)-equivariant message-passing neural network with high data efficiency, and NequIP-LR\cite{marufLearningLongRangeInteractions2025}, which augments the NequIP backbone with atomic charges and long-range Coulomb interactions so that charge transfer between atoms is treated explicitly. NequIP-LR was used for datasets that include atomic charges, and NequIP otherwise. For all systems, we used a radial cutoff of 5~\AA{} and four message-passing layers; all other hyperparameters were identical to those used for BTAH on Cu\hkl(111) in our earlier work\cite{marufLearningLongRangeInteractions2025}. Each initial training dataset was split into training (70\%), validation (15\%), and test (15\%) sets. The test accuracies of the MLIPs trained on the initial datasets (AIMD-Initial) are reported in Tables~S4--S6.

\subsection{Uncertainty-driven dynamics for active learning (UDD-AL)}

\begin{figure}[htb]
    \centering
    \includegraphics[width=\textwidth]{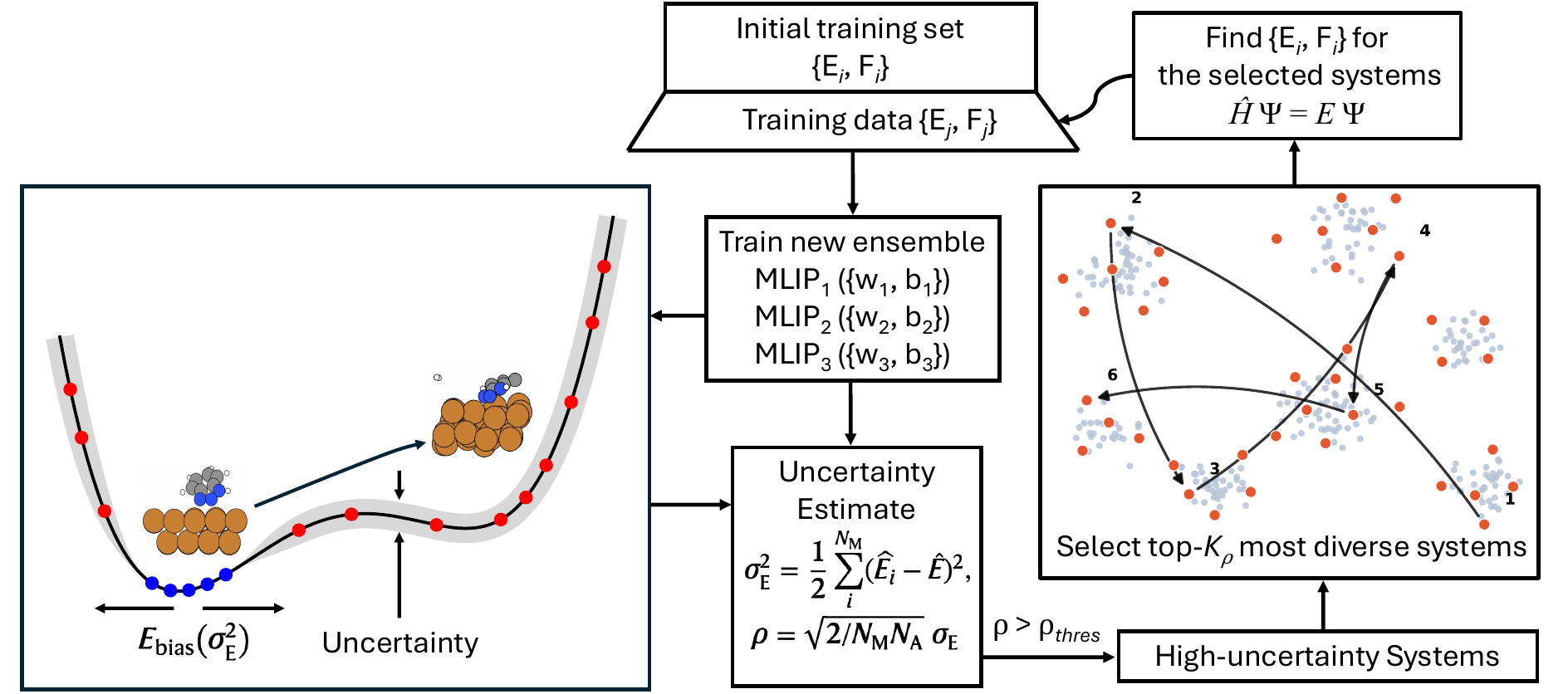}
    \caption{Overview of the UDD-AL workflow. The initial training data comprise DFT energies and forces for structures generated by AIMD. An ensemble of three MLIPs, identical in architecture and hyperparameters but initialized with different random weights ($w_{i}$) and biases ($b_{i}$), is trained to drive the MD. Because the ensemble is orders of magnitude cheaper to evaluate than DFT, it enables far longer trajectories than AIMD, while the uncertainty-derived bias potential steers these trajectories toward regions of configuration space that are underrepresented in the training data and rarely visited by unbiased AIMD (red points on the PES). Following \citet{kulichenkoUncertaintydrivenDynamicsActive2023}, the disagreement among ensemble members quantifies the model uncertainty: the variance of the predicted energies, $\sigma_E^2$, defines the bias potential, and the size-normalized uncertainty $\rho \propto \sigma_E$ serves as the selection criterion. Structures with $\rho > \rho_{\mathrm{thres}}$ are added to a candidate pool, from which the $K_{\rho}$ most diverse structures are selected by FPS in descriptor space, labeled with DFT energies and forces, and added to the training set for the next AL iteration.}
    \label{fig:udd-al}
\end{figure}

AIMD is the conventional route to generating training data for MLIPs, but its computational cost restricts sampling to short timescales, leaving rare events and sparsely visited regions of configuration space underrepresented. AL circumvents this limitation by identifying the most informative configurations for training. We use uncertainty-driven dynamics (UDD) to drive AL by biasing MD trajectories toward regions where the model is least confident (\autoref{fig:udd-al}). An ensemble of three MLIPs trained on the initial AIMD data drives the biased MD; structures whose per-atom uncertainty $\rho$ exceeds a threshold $\rho_{\mathrm{thres}}$ are collected into a candidate pool; and the $K_\rho$ most diverse structures, selected by FPS in descriptor space, are labeled with DFT and added to the training set for the next iteration. This iterative loop yields a compact yet informative training set.

Following \citet{kulichenkoUncertaintydrivenDynamicsActive2023}, we quantify the uncertainty of the model prediction as the variance of the total energies predicted by an ensemble of MLIPs,
\begin{equation}
\sigma_E^{\,2} \;=\; \frac{1}{2}\sum_{i}^{N_{\mathrm{M}}}\bigl(\widehat{E}_i-\hat{E}\bigr)^{2},
\label{eq:sigmaE}
\end{equation}
where $\widehat{E}_i$ is the energy predicted by ensemble member $i$ and $\hat{E}$ is the ensemble mean. We trained ensembles of $N_{\mathrm{M}}=3$ MLIPs with identical architectures and hyperparameters but different random initializations\cite{smith2018}. The uncertainty reported to the AL loop for a given configuration is the standard deviation rescaled by system size\cite{smith2018},
\begin{equation}
\rho \;=\; \sqrt{\,2/(N_{\mathrm{M}}N_{\mathrm{A}})\,}\;{\sigma_E},
\label{eq:rho}
\end{equation}
where $N_{\mathrm{A}}$ is the number of atoms. Configurations with $\rho > \rho_{\mathrm{thres}}$ form the candidate pool from which new training structures are selected by FPS, as described below.

To drive the MD toward high-uncertainty regions rather than waiting for thermal fluctuations to reach them, we add to the energy a Gaussian-shaped bias that depends on the ensemble variance:
\begin{equation}
E_{\mathrm{bias}}\!\left(\sigma_E^{\,2}\right) \;=\; A\,\Bigl[\,\exp\,\Bigl(\frac{\!-\,\sigma_E^{\,2}}{N_{\mathrm{M}} N_{\mathrm{A}} B^{2}}\Bigr) \;-\; 1\,\Bigr]
\label{eq:Ebias},
\end{equation}
so that $E_{\mathrm{bias}}(0)=0$ and $E_{\mathrm{bias}}\to -A$ for $\rho \gg B$. Configurations with large ensemble disagreement (high $\rho$) therefore have lower bias energies and are favored by the dynamics.
The trajectory is propagated on the combined potential $U=\hat{E}+E_{\mathrm{bias}}$. The bias force on each atom follows from the chain rule,
\begin{equation}
-\frac{\partial E_{\mathrm{bias}}}{\partial {r}}
\;=\; -\,E'_{\mathrm{bias}}\!\left(\sigma_E^{\,2}\right)\,\frac{\partial \sigma_E^{\,2}}{\partial {r}},
\qquad
-\frac{\partial \sigma_E^{\,2}}{\partial {r}}
\;=\; \sum_{i}^{N_{\mathrm{M}}}\!\bigl(\widehat{E}_i-\hat{E}\bigr)\bigl(\widehat{f}_i-\hat{f}\bigr),
\label{eq:biasforce}
\end{equation}
where $r$ denotes the position of the atom, $\widehat{f}_i$ is the force on the atom predicted by ensemble member $i$, and $\hat{f}$ is its ensemble average. Because these quantities are already computed during the forward pass, the bias forces add negligible cost.

The magnitude $A$ and width $B$ of the bias are tuned so that the average ratio of the bias and physical force magnitudes over the first few AL iterations,
\begin{equation}
\mathrm{ratio} \;=\; \frac{1}{N_{\mathrm{S}}N_{\mathrm{A}}}\sum_{I}^{\mathrm{Structures}}\sum_{J}^{\mathrm{Atoms}}\frac{\lvert\lvert\mathbf{F}^{\mathrm{bias}}_{IJ}\rvert\rvert}{\lvert\lvert\mathbf{F}^{\mathrm{true}}_{IJ}\rvert\rvert},
\label{eq:ratio}
\end{equation}
is close to the empirically optimal value of 0.36 reported for UDD-AL\cite{kulichenkoUncertaintydrivenDynamicsActive2023}. Here, $N_{\mathrm{S}}$ is the number of structures, $\mathbf{F}^{\mathrm{bias}}_{IJ} = -\partial E_{\mathrm{bias}}/\partial \mathbf{R}_{IJ}$ is the bias force on atom $J$ of structure $I$ (\autoref{eq:biasforce}), and $\mathbf{F}^{\mathrm{true}}_{IJ}$ is the physical force on the same atom predicted by the ensemble-averaged MLIP.

\subsection{Descriptor-based farthest point sampling}

Because a biased UDD trajectory tends to dwell within a single high-uncertainty region, selecting structures by an uncertainty threshold alone returns temporally correlated, nearly identical snapshots\cite{bernstein2019denovo,imbalzano2018}. To avoid spending DFT calculations on redundant structures, we add a second selection stage based on structural diversity. For each candidate configuration $\mathbf{R}_i$, we construct a fixed-length descriptor by averaging the invariant ($\ell=0$) node features of the last message-passing layer, $\mathbf{h}_{a}^{(L)}$, over all $N_{\mathrm{A}}$ atoms ($a = 1, \dots, N_{\mathrm{A}}$), using the initially trained MLIP:
\begin{equation}
\mathbf{d}_i \;=\; \frac{1}{N_{\mathrm{A}}}\sum_{a=1}^{N_{\mathrm{A}}}\mathbf{h}_{a}^{(L)}(\mathbf{R}_i),
\qquad
\tilde{\mathbf{d}}_i \;=\; \mathbf{d}_i / \|\mathbf{d}_i\|,
\label{eq:descriptor}
\end{equation}
where $L$ denotes the last message-passing layer\cite{batznerE3equivariantGraphNeural2022}. These learned features encode the chemical environments as perceived by the model and have previously been used to analyze the diversity of AL datasets\cite{smith2020anidata}. We measure the dissimilarity between two configurations by the cosine distance,
\begin{equation}
D(i,j) \;=\; 1 - \tilde{\mathbf{d}}_i\!\cdot\!\tilde{\mathbf{d}}_j.
\label{eq:dist}
\end{equation}
The candidate pool is $\mathcal{C}=\{\mathbf{R}_i: \rho_i>\rho_{\mathrm{thres}}\}$. To place uncertainty and distance on the same scale, the uncertainties are rescaled to $[0,1]$ by min--max normalization, $\hat{\rho}_i=(\rho_i-\rho_{\min})/(\rho_{\max}-\rho_{\min})$. A subset $\mathcal{S}\subset\mathcal{C}$ of $K_\rho$ structures is then constructed using an uncertainty-augmented FPS rule\cite{Eldar1994FPS,imbalzano2018,bernstein2019denovo}. The subset is seeded with the structure closest to the descriptor centroid of the pool, $\bar{\mathbf{d}}=\sum_{i}\tilde{\mathbf{d}}_i/|\mathcal{C}|$, and further structures are added one at a time:
\begin{equation}
i_{1}=\arg\min_{i\in\mathcal{C}}\bigl\|\tilde{\mathbf{d}}_i-\bar{\mathbf{d}}\bigr\|,
\quad\mathcal{S}\!\leftarrow\!\{i_1\};
\qquad
i^{\star}=\arg\max_{i\in\mathcal{C}\setminus\mathcal{S}}
\Bigl[\lambda\,\hat{\rho}_i+(1-\lambda)\min_{j\in\mathcal{S}}D(i,j)\Bigr],
\label{eq:fps-selection}
\end{equation}
where $\lambda\in[0,1]$ balances informativeness ($\lambda\to1$, pure uncertainty) against representativeness ($\lambda\to0$, pure diversity). Here, we use $\lambda=0$, i.e., purely diversity-driven selection from a pool that has already been filtered by uncertainty. Although the cosine distance is not itself a metric, $D(i,j)=\tfrac{1}{2}\|\tilde{\mathbf{d}}_i-\tilde{\mathbf{d}}_j\|^2$ for unit-normalized descriptors, so this selection is identical to FPS under the Euclidean distance between $\tilde{\mathbf{d}}_i$ and $\tilde{\mathbf{d}}_j$. The selected structures are labeled with DFT and added to the training set, and the ensemble is retrained.

\subsection{Training and active learning of MLIPs}
For each system, we first trained an initial ensemble, MLIP-Initial, on a small dataset, AIMD-Initial, drawn from short, unbiased AIMD trajectories near the known end states. Starting from MLIP-Initial, UDD-biased MD and FPS-based selection were applied iteratively to grow the training set; we denote the ensemble obtained after $n$ AL iterations as MLIP-AL$_n$. For a fair comparison, we also trained MLIPs on the same number of structures taken from continued AIMD trajectories, denoted MLIP-AIMD$_n$. NequIP was used for Li$^+$ migration in \ce{Li3OCl} and BTAH deprotonation on Cu\hkl(111), and NequIP-LR for the configurational sampling of chemisorbed BTAH on Cu\hkl(111) (Section~2 of the Supporting Information, SI). The bias parameters $A$ and $B$ (\autoref{eq:Ebias}), selected according to \autoref{eq:ratio}, are listed in Table~S7. To keep the MD stable, the bias was activated after the third AL iteration for the configurational sampling of chemisorbed BTAH, whereas for \ce{Li3OCl} and BTAH deprotonation it was applied from the first iteration.

The two systems test the approach in different ways. In \ce{Li3OCl}, the process of interest is the hop of a Li$^+$ ion into a neighboring vacancy, an activated event that unbiased MD at moderate temperatures rarely samples\cite{sivaraman2020,lips25,vandermause2020}. The uncertainty bias (\autoref{eq:Ebias} and \autoref{eq:biasforce}) is expected to push the trajectory toward the hopping transition state, where $\sigma_E^{2}$ rises, while FPS prevents the many nearly identical snapshots produced by a single crossing from dominating the DFT budget. For BTAH on Cu\hkl(111), deprotonation, Cu--N bond formation, and self-assembly on the surface are rare on MD timescales\cite{kokaljInitioModelingBonding2015,grillo2021,chang2024}. Here, UDD-AL offers the rare-event reach of metadynamics without requiring hand-picked collective variables\cite{LaioParrinello2002,yoo2021gmetad}, while FPS spreads the DFT budget across structurally distinct adsorption configurations. As shown below, however, the concerted nature of the deprotonation reaction requires additional guidance toward the reaction pathway.

\subsection{Simulation details}
In each AL iteration, MD simulations with the MLIP ensemble were run for 200 steps. Depending on the system, 40 or 50 structures were selected per iteration, either by FPS or from the structures exceeding an empirically chosen threshold $\rho_{\mathrm{thres}}$; in guided UDD-AL, 20 structures were selected from each of six trajectories (120 per iteration). The AIMD simulations used to generate the initial and comparison datasets were performed with Quantum ESPRESSO\cite{giannozziQUANTUMESPRESSOModular2009,giannozziAdvancedCapabilitiesMaterials2017} using the Verlet algorithm with a time step of 0.968~fs (20~a.u.). Details of the NEB calculations are given in the SI.

\section{Results and Discussion}

\subsection{Li$^+$ migration in \ce{Li3OCl}}

\begin{figure}[htbp]
    \centering
    \includegraphics[width=\textwidth]{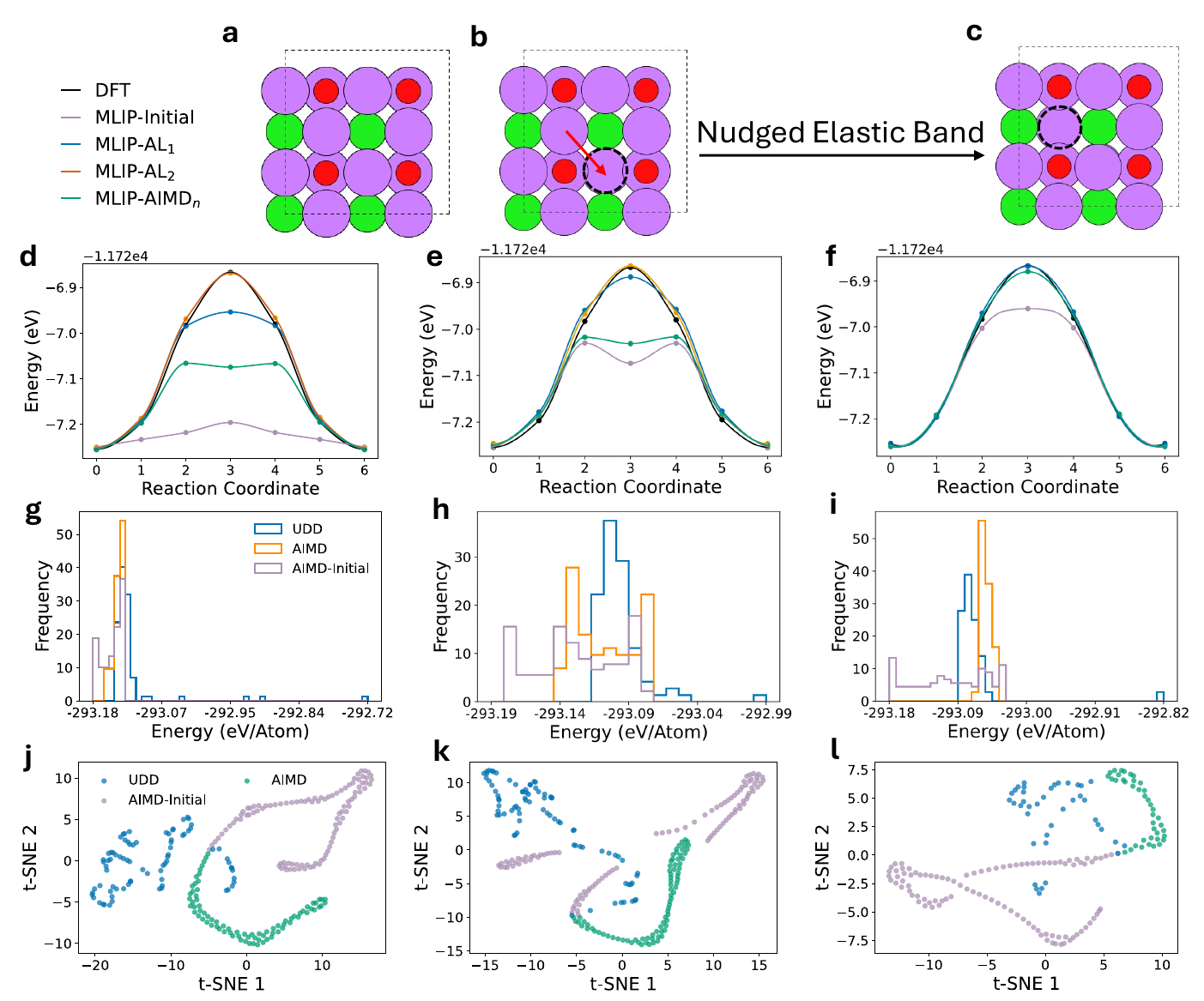}
    \caption{Li$^+$ migration in \ce{Li3OCl}. (a) Crystal structure of pristine \ce{Li3OCl}. (b) Initial and (c) final states of Li$^+$ migration in defective \ce{Li3OCl}; dashed black circles mark the Li$^+$ vacancy, and the red arrow indicates the direction of Li$^+$ movement. (d--f) NEB energy profiles from DFT, MLIP-AL$_n$, and MLIP-AIMD$_n$ trained on data sampled at (d) 300~K, (e) 500~K, and (f) 700~K. (g--i) Energy distributions of the structures collected by AIMD and UDD-AL at (g) 300~K, (h) 500~K, and (i) 700~K. (j--l) t-SNE projections of the AIMD-generated training data and UDD-AL-collected data in the descriptor space of the MLIP at (j) 300~K, (k) 500~K, and (l) 700~K.}
    \label{fig:li3ocl}
\end{figure}

\ce{Li3OCl} is an antiperovskite solid electrolyte of interest for solid-state lithium batteries. Its ionic conductivity depends strongly on the barrier for Li$^+$ migration, which determines how rapidly ions move through the lattice and hence how fast a battery can be charged and discharged.
\autoref{fig:li3ocl}a shows the crystal structure of \ce{Li3OCl}, and \autoref{fig:li3ocl}b and c show the initial and final states of a Li$^+$ ion hopping into an adjacent vacancy. Accurately modeling this process requires training data that span both the equilibrium lattice and the distorted configurations that arise as the Li$^+$ ion passes through the transition state. We therefore used UDD-AL to sample the configurations associated with Li$^+$ migration and assessed the resulting MLIPs by comparing their NEB energy profiles with DFT.

For each temperature (300, 500, and 700~K), we generated 100 structures from AIMD simulations of defective \ce{Li3OCl} to train MLIP-Initial, half from the initial state and half from the final state. Because these two states differ only in the position of the Li vacancy, we expect that training data from either state alone would suffice. We then expanded the training set with UDD-AL (dataset sizes are listed in Table~S2). In each AL iteration, 40 structures were selected by FPS from all candidates with $\rho > \rho_{\mathrm{thres}}$, which prevents nearly identical structures from being selected.

\autoref{fig:li3ocl}d--f compare the NEB energy profiles for Li$^+$ migration predicted by DFT and by the MLIPs trained at 300, 500, and 700~K, respectively. DFT predicts a migration barrier ($E_a$) of 0.39~eV.

At 300~K, MLIP-Initial predicts a barrier of only 0.05~eV, reflecting its small training set of near-equilibrium structures. MLIP-AL$_1$ raises the barrier to 0.30~eV, still 0.09~eV below DFT, and MLIP-AL$_2$ predicts 0.38~eV, within 0.01~eV of the DFT value. In contrast, MLIP-AIMD$_2$, trained on the same number of structures, predicts only 0.18~eV. Thus, two UDD-AL iterations, which add 80 structures to the training set, reduce the error in the barrier from 53.8\% (MLIP-AIMD$_2$) to 2.6\% (MLIP-AL$_2$), showing that the quality of the training data matters more than its quantity.

Similar trends are observed at 500 and 700~K, although the MLIP-AIMD$_n$ barriers improve with increasing temperature. At 500~K (\autoref{fig:li3ocl}e), the UDD-AL potentials again converge toward the DFT barrier over successive iterations, with MLIP-Initial, MLIP-AL$_1$, and MLIP-AL$_2$ predicting 0.18, 0.36, and 0.38~eV, respectively, whereas MLIP-AIMD$_2$ still substantially underestimates the barrier (0.22~eV). At 700~K (\autoref{fig:li3ocl}f), MLIP-Initial already predicts 0.30~eV, and a single UDD-AL iteration reproduces the DFT barrier (0.39~eV); MLIP-AIMD$_1$ also improves markedly, predicting 0.38~eV. Hence, UDD-AL requires two iterations to predict the barrier to within 0.01~eV at 300 and 500~K, but only one at 700~K.

This temperature dependence underscores the importance of training data quality. As the AIMD temperature increases, thermal fluctuations increasingly reach the high-energy configurations that a migrating Li$^+$ ion must traverse, and the MLIP-AIMD$_n$ barrier steadily approaches the DFT value (0.18, 0.22, and 0.38~eV at 300, 500, and 700~K, respectively). UDD-AL, by contrast, reaches these configurations directly and predicts accurate barriers at every temperature. It thus attains at low temperature the accuracy that AIMD achieves only through aggressive thermal sampling, confirming that it targets the regions of configuration space relevant to Li$^+$ migration without relying on temperature to expose them. A further advantage is that UDD-AL does not skew the training data toward high-energy structures, as high-temperature AIMD does, which can degrade the accuracy for near-equilibrium configurations.

The underestimation of the barrier by MLIP-AIMD$_n$ trained on 300 and 500~K data is consistent with the systematic softening reported by \citet{dengSystematicSofteningUniversal2025}, who found that universal MLIPs trained on near-equilibrium structures underestimate the energies and forces of out-of-distribution, high-energy structures because they underestimate the curvature of the PES. The energy profiles predicted by MLIP-Initial and MLIP-AIMD$_n$ likewise show reduced curvature, which translates directly into lower migration barriers. UDD-AL counteracts this softening by supplying training data from precisely these high-energy regions.

To understand the origin of these differences, we compared the energy distributions of the structures sampled by AIMD and UDD-AL (\autoref{fig:li3ocl}g--i). UDD-AL samples many more high-energy structures, extending well beyond the range covered by AIMD at 300 and 500~K. These distorted configurations likely resemble the local environments that the Li$^+$ ion and its neighbors adopt during migration. To compare the datasets from the perspective of the model, we projected the learned descriptor of each structure (\autoref{eq:descriptor}), in which structurally similar atomic environments lie close together, onto two dimensions using t-distributed stochastic neighbor embedding (t-SNE)\cite{maatenVisualizingDataUsing2008}. The t-SNE projections (\autoref{fig:li3ocl}j--l) show that, even where their energy ranges overlap, the initial training data and the UDD-AL data occupy clearly separated regions of descriptor space, confirming that UDD-AL supplies information that is genuinely new to the model.

\begin{table}[htbp]
\centering
\caption{Migration barriers ($E_a$) and distances (\AA) between the migrating Li$^+$ ion and its first and second nearest O and Cl neighbors at the transition state, predicted by DFT, MLIP-AIMD$_n$, and MLIP-AL$_n$ trained at different temperatures. Values closer to DFT are shown in bold.}
\label{tab:li3ocl-bond-lengths}
\begin{tabular}{lcccccc}
\hline
Method & Temperature & $E_a$ (eV) & Li--O 1st & Li--O 2nd & Li--Cl 1st & Li--Cl 2nd \\
\hline
DFT       & - & 0.39          & 1.758 & 2.978 & 2.287          & 2.287          \\
\hline
MLIP-AIMD$_2$ & \multirow{2}{*}{300~K} & 0.18          & 1.824 & 2.918 & \textbf{2.288} & \textbf{2.290} \\
MLIP-AL$_2$  &   & \textbf{0.38} & \textbf{1.752} & \textbf{2.976} & 2.297          & 2.302          \\
\hline
MLIP-AIMD$_2$ & \multirow{2}{*}{500~K}  & 0.22          & 1.776 & 2.943 & 2.303          & 2.309          \\
MLIP-AL$_2$  &  & \textbf{0.38} & \textbf{1.750} & \textbf{2.979} & \textbf{2.295} & \textbf{2.300} \\
\hline
MLIP-AIMD$_1$ & \multirow{2}{*}{700~K} & 0.38          & 1.753 & 3.010 & \textbf{2.298} & \textbf{2.308} \\
MLIP-AL$_1$ &   & \textbf{0.39} & 1.763 & \textbf{2.982} & 2.299          & 2.312          \\
\hline
\end{tabular}
\end{table}

Beyond the barrier height, the geometry of the transition state must also be predicted accurately if MLIPs are to be used to simulate reaction pathways. We therefore compared the transition-state structures predicted by DFT, MLIP-AIMD$_n$, and MLIP-AL$_n$ (\autoref{tab:li3ocl-bond-lengths}). At 300 and 500~K, MLIP-AL predicts the distances between the migrating Li$^+$ ion and both its first and second nearest O neighbors closer to DFT than MLIP-AIMD does; at 300~K, for example, the errors are 0.006 and 0.002~\AA{} for MLIP-AL$_2$ versus 0.066 and 0.060~\AA{} for MLIP-AIMD$_2$. At 700~K, both MLIPs reproduce the first Li--O distance to within 0.005~\AA{}, but MLIP-AL is again more accurate for the second (0.004 versus 0.032~\AA{}). This more accurate transition-state geometry is consistent with the more accurate barriers predicted by MLIP-AL, even though MLIP-AIMD reproduces the Li--Cl distances slightly better at 300 and 700~K.

\begin{figure}[htbp]
    \centering
    \includegraphics[width=\textwidth]{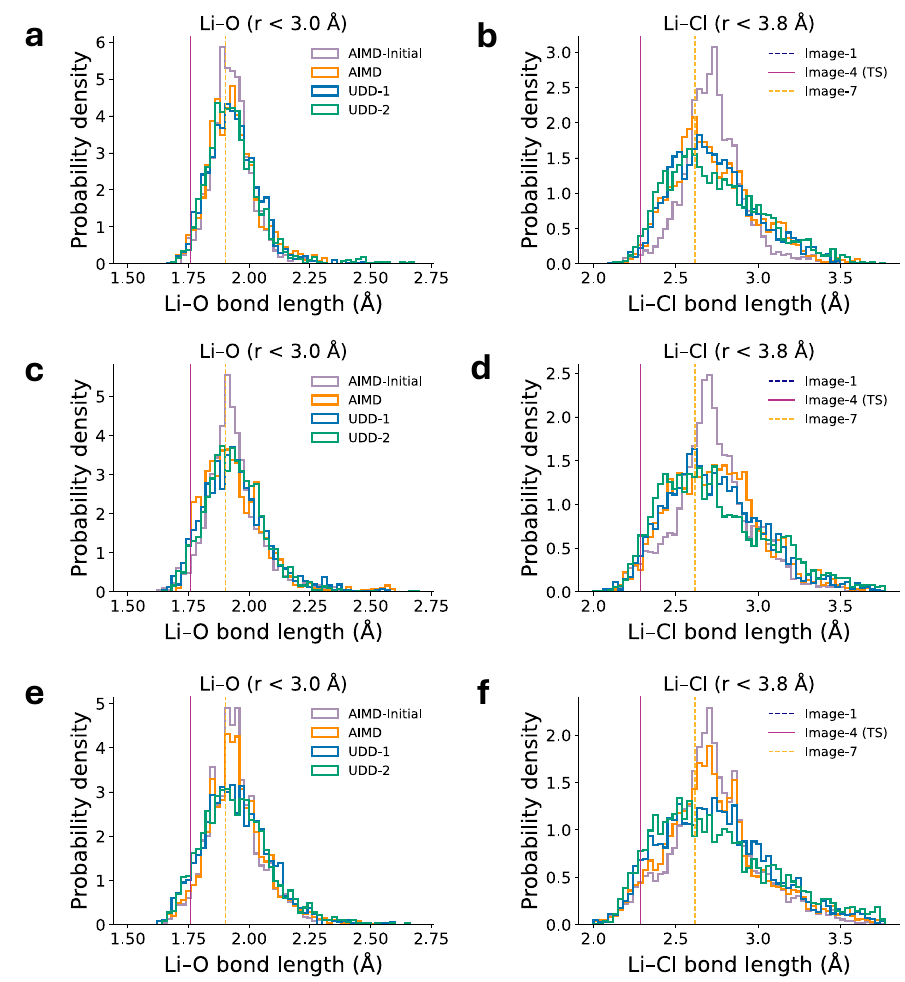}
    \caption{Distributions of Li--O and Li--Cl bond lengths in defective \ce{Li3OCl} structures sampled by AIMD and UDD-AL at (a, b) 300~K, (c, d) 500~K, and (e, f) 700~K. Dashed vertical lines mark the bond lengths in the DFT-optimized initial and final states of the NEB pathway, and solid vertical lines mark the bond lengths at the transition state; these reference values are the same in all panels.}
    \label{fig:li3ocl-bond-length-histogram}
\end{figure}
 
To relate these differences to the sampled data, \autoref{fig:li3ocl-bond-length-histogram} shows the distributions of Li--O and Li--Cl bond lengths in the structures collected by each method. Bond lengths near the transition-state values are of particular interest, because better sampling of this region should improve the predicted transition-state geometry and energy, and hence the migration barrier. AIMD-Initial yields a sharp, narrow distribution centered near the equilibrium bond length at all temperatures, reflecting its limited structural diversity. In contrast, the structures collected in the first and second UDD-AL iterations (UDD-1 and UDD-2) show broader distributions than both AIMD-Initial and continued AIMD at every temperature, indicating that UDD-AL avoids repeatedly resampling near-equilibrium configurations and instead collects new, informative structures in the tails of the distribution. For Li--Cl (\autoref{fig:li3ocl-bond-length-histogram}b, d, and f), UDD-AL clearly shifts the distribution toward the transition-state bond length relative to AIMD at all three temperatures. For Li--O (\autoref{fig:li3ocl-bond-length-histogram}a, c, and e), UDD-AL and AIMD are comparable at 300 and 500~K, but UDD-AL better captures the transition-state bond length at 700~K.

\begin{figure}[htbp]
    \centering
    \includegraphics[width=\textwidth]{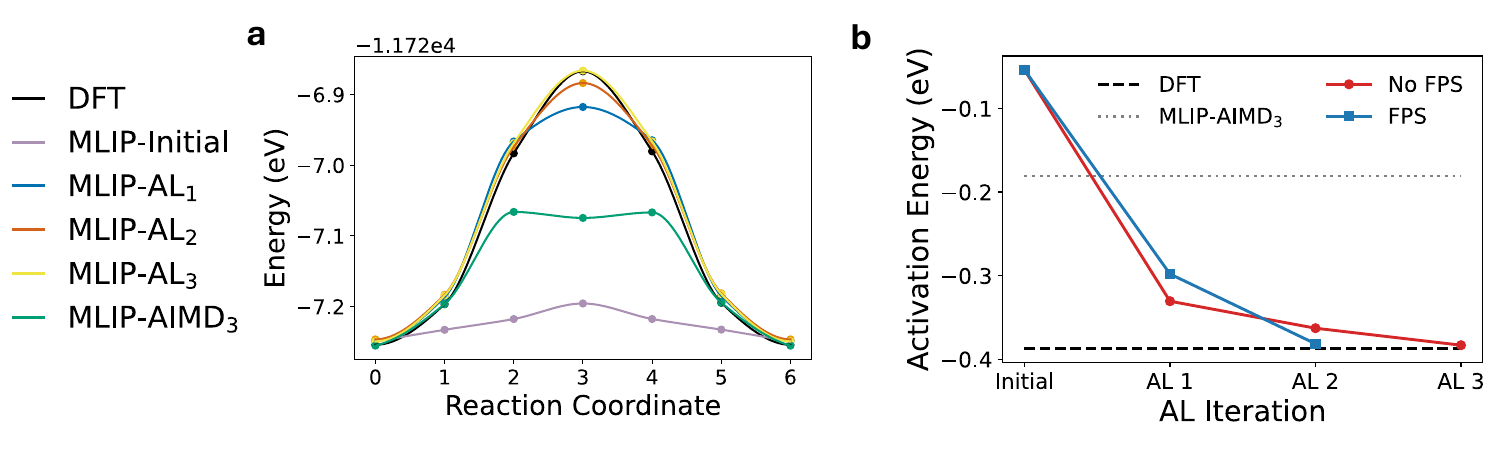}
    \caption{Effect of FPS-based selection on UDD-AL for Li$^+$ migration in defective \ce{Li3OCl} at 300~K. (a) NEB energy profiles from DFT and from MLIPs trained on UDD-AL data selected by uncertainty ranking alone, without FPS. (b) Migration barrier as a function of AL iteration with and without FPS-based selection. With FPS, UDD-AL reaches the DFT barrier in fewer AL iterations.}
    \label{fig:FPS}
\end{figure}

Finally, we examined how FPS-based selection improves data efficiency. \autoref{fig:FPS}a shows the evolution of the NEB profile when FPS is not used, that is, when each AL iteration adds the 40 most uncertain structures rather than 40 uncertain structures that are also diverse in descriptor space (as in \autoref{fig:li3ocl}d). Without FPS, the barrier improves gradually, from 0.33~eV after the first iteration to 0.36~eV after the second and 0.38~eV after the third, requiring three iterations to approach the DFT value of 0.39~eV. With FPS, the same accuracy is reached in only two iterations (0.30~eV after the first and 0.38~eV after the second; \autoref{fig:FPS}b). Enforcing diversity in descriptor space, rather than relying on uncertainty ranking alone, therefore allows UDD-AL to converge to the DFT barrier with fewer DFT calculations.

\subsection{Deprotonation of benzotriazole (BTAH) on Cu\hkl(111)}

\begin{figure}[htbp]
    \centering
    \includegraphics[width=\textwidth]{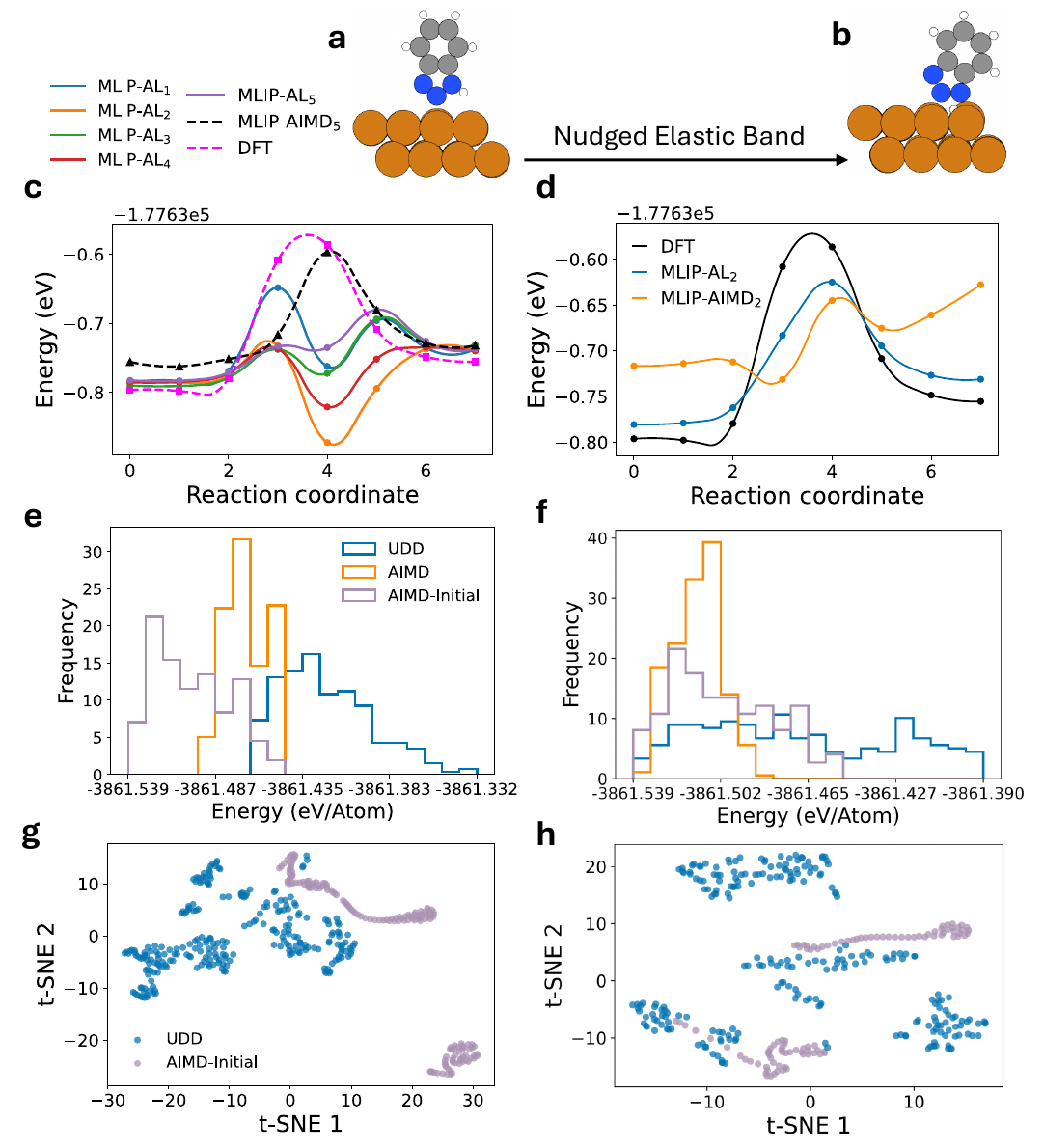}
    \caption{Deprotonation of BTAH on Cu\hkl(111) and comparison of the PESs predicted by different methods. (a) Chemisorbed BTAH (reactant), which upon deprotonation becomes (b) \ce{BTA-} bonded to the surface through two Cu--N bonds (product). The left column (c, e, g) corresponds to unguided UDD-AL, in which data are sampled from a single biased MD trajectory, and the right column (d, f, h) corresponds to guided UDD-AL, in which data are sampled from six parallel biased MD trajectories initiated from images linearly interpolated between the states in (a) and (b). (c, d) NEB energy profiles from DFT, MLIP-AIMD$_n$, and MLIP-AL$_n$ at each AL iteration. (e, f) Energy distributions of the structures collected by UDD-AL and AIMD. (g, h) t-SNE projections of the training data and UDD-AL-collected data in descriptor space. The NEB profile of MLIP-Initial for the unguided scheme is shown in Figure~S4.}
    \label{fig:Cu-BTA-deprotonated}
\end{figure}

BTAH is a widely used corrosion inhibitor that protects the Cu interconnects of integrated circuits during chemical mechanical planarization. In alkaline environments, BTAH adsorbed on Cu deprotonates to \ce{BTA-}, which binds to the surface through two N atoms. \autoref{fig:Cu-BTA-deprotonated}a and b show the reactant and product states of this reaction. It is a particularly demanding test for MLIPs because its transition state differs substantially from both end states, and because deprotonation involves a simultaneous change in chemical state (BTAH $\rightarrow$ \ce{BTA-} + \ce{H+}) and in adsorption configuration: the molecule changes from an upright orientation bound through a single Cu--N bond (2.020~\AA{}) to a tilted orientation ($32.8^\circ$) bound through two Cu--N bonds (1.968 and 2.005~\AA{}). The NEB pathway, resolved using eight images including the two end states, shows that this reorientation occurs gradually. At image 3, the molecule is rotated by $6.9^\circ$ relative to the Cu plane. At image 4, the rotation increases to $15.3^\circ$, and the hydrogen atom has already traveled 2.225~\AA{} from its initial position, with only 0.240~\AA{} remaining to its final position. Overall, the hydrogen atom travels 2.458~\AA{} along the pathway, mostly in its early stages, indicating that proton transfer precedes the full reorientation of the molecule into its final adsorption configuration. Because the model uncertainty arises from both the change in chemical state and the change in configuration, predicting the PES of this reaction is challenging for MLIPs. We therefore used UDD-AL to sample this reaction and assessed through NEB calculations whether the biased dynamics can capture the PES near the transition state.

\autoref{fig:Cu-BTA-deprotonated} compares the reaction pathways predicted by DFT, MLIP-AIMD$_n$, and MLIP-AL$_n$; DFT predicts a deprotonation barrier of 0.21~eV. We first examined the effect of the uncertainty bias alone (unguided UDD-AL), applied from the first AL iteration. The AIMD-Initial dataset consists of 150 structures sampled from 500~K AIMD trajectories (50 each) of the initial state, the final state, and a tilted chemisorbed BTAH configuration. Five AL iterations then added 250 structures, 50 per iteration, selected from configurations exceeding the uncertainty threshold $\rho_{\mathrm{thres}}$. \autoref{fig:Cu-BTA-deprotonated}c shows the NEB profiles predicted after each iteration. Because the initial training set already contains configurations similar to images 0, 3, and 7, MLIP-AL$_1$ reproduces the DFT energies of these images most closely, while the barrier region remains poorly described ($E_a = 0.14$~eV). As the biased dynamics explores new regions of configuration space, the energies of images 3--5 deteriorate after the second iteration, and a pronounced spurious minimum appears at image 4 ($E_a = 0.05$~eV). This failure occurs where the geometry changes most sharply: the concerted change in Cu--N bonding and adsorption configuration that accompanies proton transfer produces a locally complex PES that the model cannot capture without nearby training data. The third and fourth iterations progressively correct images 4 and 5 as more configurations from this region enter the training set, and the fifth iteration gives the best description of the barrier among the unguided iterations ($E_a = 0.10$~eV). Rather than converging smoothly, successive iterations thus redistribute accuracy unevenly along the pathway, improving some images at the expense of others. Even so, MLIP-AIMD$_5$, trained on the same amount of data, reproduces the barrier more accurately than the best unguided UDD-AL model ($E_a = 0.16$~eV versus 0.21~eV from DFT). This result is notable because the UDD-sampled structures span a wider energy range than those from AIMD (\autoref{fig:Cu-BTA-deprotonated}e) and lie clearly outside the training data in descriptor space (\autoref{fig:Cu-BTA-deprotonated}g). Energetic and structural diversity alone therefore does not guarantee an accurate transition state: the uncertainty bias drives the dynamics toward unexplored, high-uncertainty configurations, but it carries no information about the reaction coordinate and therefore cannot reliably sample the narrow region around image 4 where the concerted bond breaking and reorientation occur.

To sample the reactive region more effectively, we introduced guided UDD-AL. Rather than relying on the bias alone to find the pathway, we initiated the biased MD from linearly interpolated, unrelaxed images between the two end states. Instead of a single biased trajectory, we ran six independent 200-step simulations, one from each intermediate image, and in each AL iteration selected 20 uncertain structures per simulation by FPS. Over two AL iterations, this procedure yielded 240 structures, starting from an MLIP-Initial trained on only 100 AIMD structures (50 each from the initial and final states; Table~S3). With guided sampling, MLIP-AL$_2$ reproduces the DFT energy profile far more accurately than MLIP-AIMD$_2$ along the entire pathway (\autoref{fig:Cu-BTA-deprotonated}d): it predicts a barrier of 0.16~eV, compared with 0.21~eV from DFT, whereas MLIP-AIMD$_2$, trained on the same amount of data, predicts only 0.07~eV and severely underestimates the energies throughout the barrier region. This outcome reverses the unguided case, in which MLIP-AIMD$_5$ outperformed MLIP-AL$_5$. The guided scheme also samples a wider energy range than the unguided scheme (\autoref{fig:Cu-BTA-deprotonated}f versus e), and because six parallel trajectories replace a single one, the collected structures are less clustered in descriptor space (\autoref{fig:Cu-BTA-deprotonated}h). To isolate the contribution of the uncertainty bias, we repeated the guided BTAH sampling with the same seeding from interpolated intermediate structures but without the bias. Figure~S2 compares the NEB trajectories from MLIP-AL$_2$-bias (with bias), MLIP-AL$_2$ (without bias), MLIP-AIMD$_2$, and DFT. Relative to the DFT barrier of 0.21~eV, MLIP-AL$_2$-bias predicts 0.16~eV and MLIP-AL$_2$ predicts 0.15~eV. Adding the uncertainty bias to the seeded simulations therefore brings the barrier closer to the DFT reference and further improves the predicted transition state and NEB pathway, showing that seeding and biasing act as complementary rather than redundant ingredients.

The comparison between the two schemes shows how a simple modification of the sampling strategy can substantially improve the result. Guided UDD-AL produces an accurate MLIP using 340 structures in total (100 initial AIMD structures plus 240 collected over two AL iterations), whereas the unguided scheme used 400 structures (150 initial AIMD structures plus 250 collected over five AL iterations) without reaching comparable accuracy. Guided UDD-AL thus requires both fewer structures and fewer AL iterations, demonstrating that minimal guidance toward the reaction pathway substantially improves the data efficiency of AL.
 
Finally, to test whether UDD-AL carries over to other MLIP architectures, we applied it to NequIP-LR\cite{marufLearningLongRangeInteractions2025}, which explicitly includes atomic charges, to sample the configurations of chemisorbed BTAH on Cu\hkl(111). Although trained only on 300~K data, the NequIP-LR ensemble sampled configurations that are more diverse than those from AIMD, reaching higher-energy regions of the PES that are conventionally accessed only by high-temperature AIMD, while avoiding oversampling of nearly identical structures (Section~2 of the SI).

\subsection{Dynamics metrics}
\begin{figure}[htbp]
    \centering
    \includegraphics[width=0.8\textwidth]{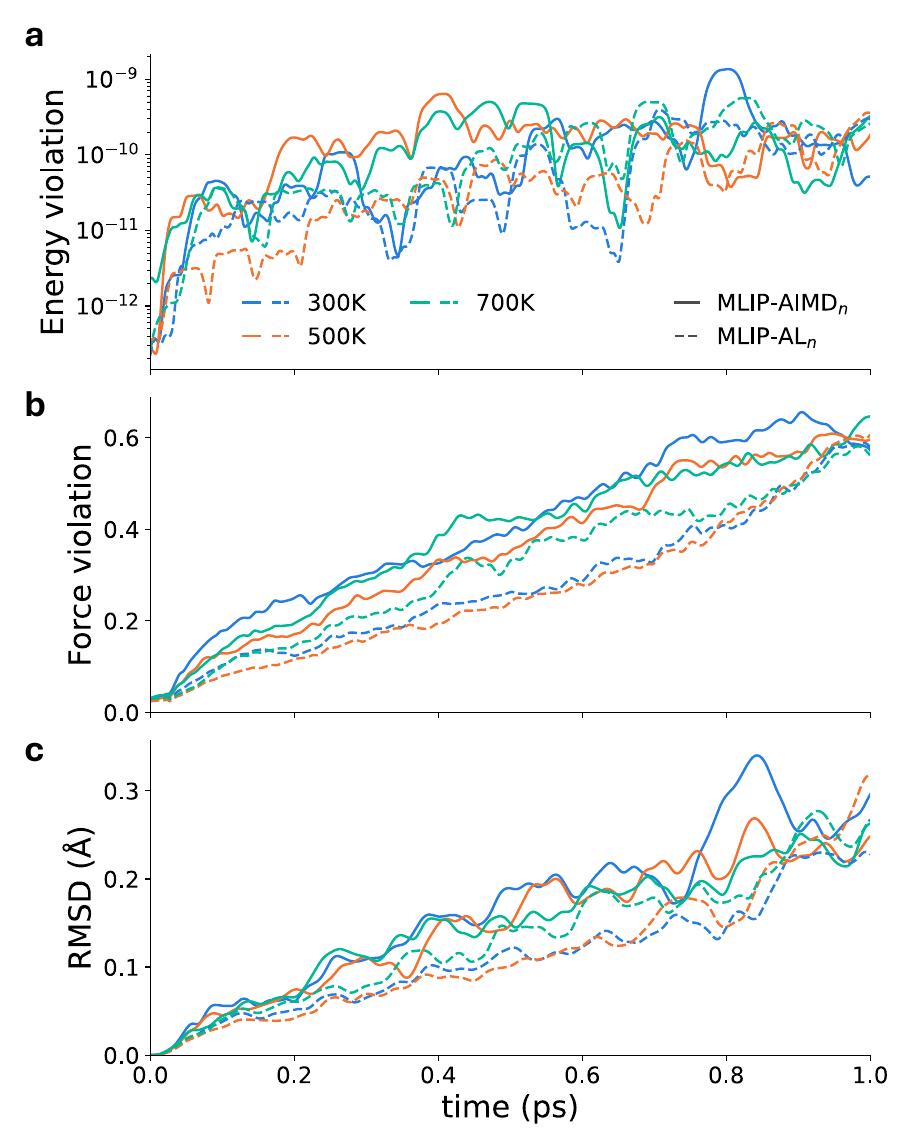}
    \caption{Dynamic accuracy of MLIP-AIMD$_n$ and MLIP-AL$_n$ relative to AIMD during 1~ps of MD at 400~K in defective \ce{Li3OCl}, with all trajectories started from the same initial structure and velocities. (a) Energy violation, (b) force violation, and (c) RMSD between each MLIP trajectory and the reference AIMD trajectory. Solid and dashed lines denote MLIP-AIMD$_n$ and MLIP-AL$_n$, respectively, and colors indicate the temperature of the training data (300, 500, and 700~K). Curves are smoothed over a 50~fs window for clarity. }
    \label{fig:dynamic-metrics}
\end{figure}

To assess whether the improved static accuracy on the PES carries over to dynamics, we ran 1~ps MD simulations on defective \ce{Li3OCl} with a 1~fs timestep at 400~K with MLIP-AIMD$_n$ and MLIP-AL$_n$ trained on 300, 500, and 700~K data. All trajectories start from the DFT-relaxed defective \ce{Li3OCl} supercell with the same initial velocities. To evaluate the deviation in the trajectories generated by the MLIPs from the true AIMD trajectory, we computed three metrics at each timestep $t$: energy violation (EV), force violation (FV), and root-mean-square deviation (RMSD)\cite{bihaniEGraFFBenchEvaluationEquivariant2024},
\begin{align}
\mathrm{EV}(t) &= \frac{\left(E^{\mathrm{MLIP}}(t) - E^{\mathrm{AIMD}}(t)\right)^{2}}{E^{\mathrm{MLIP}}(t)^{2} + E^{\mathrm{AIMD}}(t)^{2}},
\label{eq:energy-violation}\\
\mathrm{FV}(t) &= \frac{\lVert \mathbf{F}^{\mathrm{MLIP}}(t) - \mathbf{F}^{\mathrm{AIMD}}(t) \rVert_{2}}{\lVert \mathbf{F}^{\mathrm{MLIP}}(t) \rVert_{2} + \lVert \mathbf{F}^{\mathrm{AIMD}}(t) \rVert_{2}},
\label{eq:force-violation}\\
\mathrm{RMSD}(t) &= \left[\frac{1}{N}\sum_{i=1}^{N}\lVert\mathbf{r}_i^{\mathrm{MLIP}}(t)-\mathbf{r}_i^{\mathrm{AIMD}}(t)\rVert^{2}\right]^{1/2},
\label{eq:rmsd}
\end{align} 
where $E$ is the total energy, $\mathbf{F}$ is the $3N$-dimensional vector of atomic forces, $\mathbf{r}_i$ is the unwrapped position of atom $i$, $N$ is the number of atoms, and the superscripts denote the trajectory from which each quantity is taken. \autoref{fig:dynamic-metrics} shows the time evolution of (a) the energy
violation, (b) the force violation, and (c) the RMSD between the MLIP and
AIMD trajectories over 1~ps of MD at 400~K, for MLIP-AIMD$_n$ (solid
lines) and MLIP-AL$_n$ (dashed lines) trained on 300, 500, and 700~K
data. The energy violation remains small for all models (below $\sim10^{-9}$), and MLIP-AL$_n$ generally stays lower than MLIP-AIMD$_n$ over the first 0.7~ps. The force violation and RMSD grow with time for all models, as expected for trajectories diverging from a common starting point, but more slowly for MLIP-AL$_n$. At 0.6~ps, for example, the force violation is 0.28--0.38 for MLIP-AL$_n$ compared with 0.43--0.48 for MLIP-AIMD$_n$, and MLIP-AL$_n$ avoids the sudden RMSD increase to 0.34~\AA{} seen for MLIP-AIMD$_2$ (300~K) near 0.85~ps. We also note that MLIP-AL$_n$ trained at the lower temperatures of 300 and 500~K generally show the smallest violations among all MLIPs. This suggests that training MLIPs on low-temperature data augmented by UDD-AL leads to better tracking of the true dynamics.

\section{Conclusions}

In this work, we showed that the quality of training data, rather than its quantity, determines whether MLIPs can accurately describe the high-energy regions of the PES that govern transitions between stable states. We assessed UDD-AL, combined with FPS-based selection, as a strategy for generating such data for two systems of increasing complexity: Li$^+$ migration in bulk \ce{Li3OCl} and the deprotonation of BTAH on Cu\hkl(111). For \ce{Li3OCl}, MLIPs trained on AIMD data at 300~K and 500~K substantially underpredict the migration barrier (0.18 and 0.22~eV, respectively, versus 0.39~eV from DFT), consistent with the systematic softening of MLIPs trained on near-equilibrium configurations, and recover the correct barrier only when trained on 700~K data. In contrast, UDD-AL predicts the barrier to within 0.01~eV of DFT at every temperature, reducing the error at 300~K from 53.8\% to 2.6\% after only two AL iterations that add 80 structures to the training set. The improvement extends beyond energetics: UDD-AL-trained MLIPs also reproduce the transition-state geometry more accurately, with errors in the Li--O distances below 0.01~\AA{} compared with 0.06--0.07~\AA{} for the AIMD-trained MLIP at 300~K. The energy histograms, descriptor-space projections, and bond-length distributions reveal the origin of this improvement: the biased dynamics visits distorted, high-energy configurations that AIMD rarely samples and that are genuinely new from the perspective of the model. UDD-AL thus achieves at low temperature the accuracy that AIMD attains only through aggressive thermal sampling, without skewing the training set toward high-energy structures at the expense of near-equilibrium configurations. The results also translate to MD, where UDD-AL allows the MLIP to closely track the true dynamics.

Our results also show that high model uncertainty, while a useful signal, is not by itself sufficient for efficient sampling. First, the uncertain configurations encountered along a biased trajectory are often highly correlated, so selecting them by uncertainty ranking alone adds redundant data. Selecting uncertain structures that are also diverse in the descriptor space of the MLIP through FPS reduced the number of AL iterations required to reach DFT accuracy for the \ce{Li3OCl} barrier from three to two. Second, for chemical reactions involving drastic rearrangements of atomic positions, such as the concerted Cu--N bond reorganization, hydrogen transfer, and molecular reorientation during BTAH deprotonation, configuration space contains many directions of high uncertainty, and the uncertainty bias carries no information about which of them leads along the reaction coordinate. Consequently, UDD-AL launched from a single trajectory generated energetically diverse data, but the resulting MLIPs distributed accuracy unevenly along the pathway, produced a spurious minimum near the transition state, and underestimated the barrier even after five AL iterations. Minimal guidance resolved this problem: by initiating parallel biased trajectories from images linearly interpolated between the end states, guided UDD-AL accurately reproduced the barrier after two AL iterations using 340 structures in total, compared with 400 structures and five iterations for the unguided scheme, whereas an AIMD-trained MLIP with the same amount of data severely underestimated it. Overall, these results show that biased dynamics learns the PES more efficiently than unbiased dynamics, provided that the uncertainty bias is complemented by diversity-based selection and, for reactive events, by a coarse description of the reaction path.

An important question is what new capabilities of MLIPs are enabled by training with UDD-AL and FPS. Here, we demonstrated two such capabilities: accurately predicting the PES, transition-state geometry, and energy barrier for ion migration in a solid electrolyte and for a chemical reaction at a metal--molecule interface. Harnessing MLIPs for diverse problems in chemistry and materials science will require broadening their evaluation beyond conventional metrics, namely energy and force errors on test sets drawn from the training data distribution~\cite{bihaniEGraFFBenchEvaluationEquivariant2024}. Properties derived from the PES, such as transition states, reaction pathways, and energy barriers, probe regions of configuration space that are sparsely represented in typical training data and therefore test both the interpolation and extrapolation ability of a potential; they should become a standard part of assessing MLIP transferability. We believe that UDD-AL will be a useful tool for MD simulations involving rare events that strongly affect measured properties, such as ion hopping in solid electrolytes and bond breaking and formation at interfaces. The approach also generated diverse, high-energy configurations when applied to the long-range, charge-aware NequIP-LR potential, suggesting that it is not tied to a specific MLIP architecture. Finally, the BTAH deprotonation reaction studied here is central to the corrosion inhibition of Cu: in alkaline environments, BTAH bonded to the surface through a single Cu--N bond in an upright orientation converts to tilted \ce{BTA-} bonded through two Cu--N bonds. MLIPs trained with guided UDD-AL can therefore capture pH-dependent changes in the adsorption configuration of BTAH and help predict its corrosion inhibition performance more accurately, for example during the chemical mechanical planarization of Cu interconnects. More broadly, by enabling MLIPs to learn the high-energy regions of the PES near transition states from compact training sets with near-DFT accuracy, UDD-AL combined with diversity-based selection and minimal guidance offers a general, data-efficient route to simulating reactive and rare-event processes, from ion transport in energy materials to catalysis and interfacial chemistry, that remain out of reach for MLIPs trained through conventional sampling.

\section{Acknowledgments}
This work was supported by the Global Research Outreach program of Samsung Advanced Institute of Technology (Project No. IO250324-12412-01). We acknowledge Lonestar6 research allocations (DMR24029) at the Texas Advanced Computing Center (TACC) for providing computational resources that have contributed to the research results reported within this paper. This work also used the Texas Tech REPACSS CPU and GPU resources through allocations MAT250086 and CHE260122 from the Advanced Cyberinfrastructure Coordination Ecosystem: Services \& Support (ACCESS) program, which is supported by U.S. National Science Foundation grants \#2138259, \#2138286, \#2138307, \#2137603, and \#2138296.  During the preparation of this work, the authors used Claude to improve the clarity of writing and grammar. After using this tool, the authors reviewed and edited the content as needed and take full responsibility for the content of the publication.

\section{Supporting Information}
Analysis of MLIPs trained on pristine \ce{Li3OCl}; configurational sampling of BTAH on Cu\hkl(111) with NequIP-LR; guided sampling of BTAH deprotonation without the uncertainty bias; dataset sizes; model accuracies; UDD-AL parameters; additional NEB energy profiles; and details of the NEB calculations.
\bibliography{manual,zotero}



\section*{Supplementary material}

# Supporting Information: Learning Transition States and Reaction Barriers Efficiently through Uncertainty-Driven Dynamics with Machine Learning Interatomic Potentials


Moin Uddin Maruf,[†] Sungmin Kim,[‡] and Zeeshan Ahmad[*,†]

†*Department of Mechanical and Aerospace Engineering, Texas Tech University, Lubbock, Texas 79409, USA*

‡*Material Technology Team, Semiconductor R&D Center, Samsung Electronics, Suwon 16678, Republic of Korea*

E-mail: zeeahmad@ttu.edu


## $Li^+$ migration in $Li_3OCl$

### MLIPs trained on pristine $Li_3OCl$ data

To test the extrapolability of UDD-AL-trained MLIPs, we also trained MLIPs on pristine $Li_3OCl$, starting from an initial dataset of 400 structures curated with AIMD at 300, 500, and 700 K. Beyond the barrier height, the absolute position of the predicted energy profile provides a more stringent test, and here the pristine-trained potentials reveal a serious weakness. We quantify the shift as the offset of the predicted endpoint energy from the DFT reference. At 300 K (Figure S3a), MLIP-Initial and MLIP-$AL_1$ sit about 0.38 and 0.35 eV below the DFT curve, a nearly uniform displacement that leaves the relative profile

largely intact. The subsequent iterations, however, drift catastrophically, with MLIP-$AL_2$, MLIP-$AL_3$, and MLIP-$AL_4$ displaced by roughly 5.5, 6.9, and 6.8 eV below DFT, offsets so large that the panel requires broken axes to show the curves together. This drift does not buy any improvement in the barrier, which remains confined to 0.23–0.27 eV across all iterations, well below the DFT value of 0.39 eV, so that the most heavily shifted models (MLIP-$AL_3$ and MLIP-$AL_4$) are no closer to DFT than MLIP-Initial. The shift is moreover not perfectly rigid but deepens toward the saddle point, and this additional sag at the peak is precisely what flattens the predicted barrier relative to DFT.

At 500 K (Figure S3b), the curves collapse onto the DFT profile, with every model including MLIP-Initial lying within about 0.07 eV of the reference and the barriers clustered tightly between 0.34 and 0.36 eV. The AL iterations neither displace the curves nor change the barrier appreciably, so MLIP-Initial is already adequate and the additional sampling is largely redundant.

At 700 K (Figure S3c), the first three iterations actually reduce the offset relative to MLIP-Initial, which begins 0.20 eV below DFT, so that MLIP-$AL_1$, MLIP-$AL_2$, and MLIP-$AL_3$ come to within 0.02–0.05 eV of the reference. This apparent convergence of the absolute energy is not mirrored by the barrier, which scatters around the DFT value without settling, from 0.33 eV for MLIP-$AL_2$ to 0.42 eV for MLIP-$AL_4$. The final iteration then breaks the trend entirely, as MLIP-$AL_4$ is displaced 0.77 eV below DFT even though its barrier of 0.42 eV lies within about 0.03 eV of the reference.

This decoupling of the barrier from the absolute energetics is the central reason the pristine-trained approach is unreliable. Because the barrier is a difference between two points on the same curve, a large but roughly uniform vertical shift can leave it deceptively accurate, as MLIP-$AL_4$ shows at 700 K and as MLIP-$AL_2$ through MLIP-$AL_4$ show at 300 K, where barriers of order 0.2–0.4 eV are extracted from curves displaced by several eV. Agreement in the barrier alone therefore cannot certify that the potential has learned the correct energetics. A model whose absolute energies are wrong by tenths of an eV or more

cannot be trusted for defect formation energies, relative phase stability, or any property that depends on energies rather than their differences, and a migration barrier that happens to fall close to DFT under such a shift is fortuitous rather than a sign of a reliable potential. Crucially, the active-learning iterations do not correct this drift, and at 300 K and 700 K they introduce it, confirming that without data anchoring the migration region UDD-AL steers the pristine potential into configurations that corrupt the absolute energy scale. This reinforces the conclusion that task-relevant anchoring, rather than descriptor-space novelty alone, is what makes the barrier prediction trustworthy.

# BTAH on Cu$(1\,1\,1)$ surface

## Configurational space search of BTAH with a long-range MLIP

Next, we explored the configurational space of BTAH adsorbed on the Cu$(1\,1\,1)$ surface, an interfacial system whose properties are greatly influenced by the charge transfer between the Cu surface and adsorbate. The initial dataset generated using AIMD in our previous work[1] contains both chemisorbed and physisorbed states of BTAH as shown in Fig. S1a and b, labeled with atomic Hirshfeld charges. Fig. S1c and d show the structures and charge distribution between the surface and the adsorbate for chemisorbed and physisorbed states. Both states differ greatly in terms of BTAH position and charge distribution, underscoring the necessity of an explicit treatment of atomic charges in MLIPs.

We employed NequIP-LR,[1] a long-range MLIP that captures charge transfer between the adsorbate and the surface through electronic degrees of freedom, to demonstrate the general applicability of UDD to MLIPs. Because charge transfer is treated explicitly, NequIP-LR provides an improved description of the surface-adsorbate interaction when partial charges are present in the dataset.

Starting from the same training dataset, which was collected from AIMD at 300 K, we ran UDD-AL at 300 K and 700 K and compared the sampled structures with those obtained

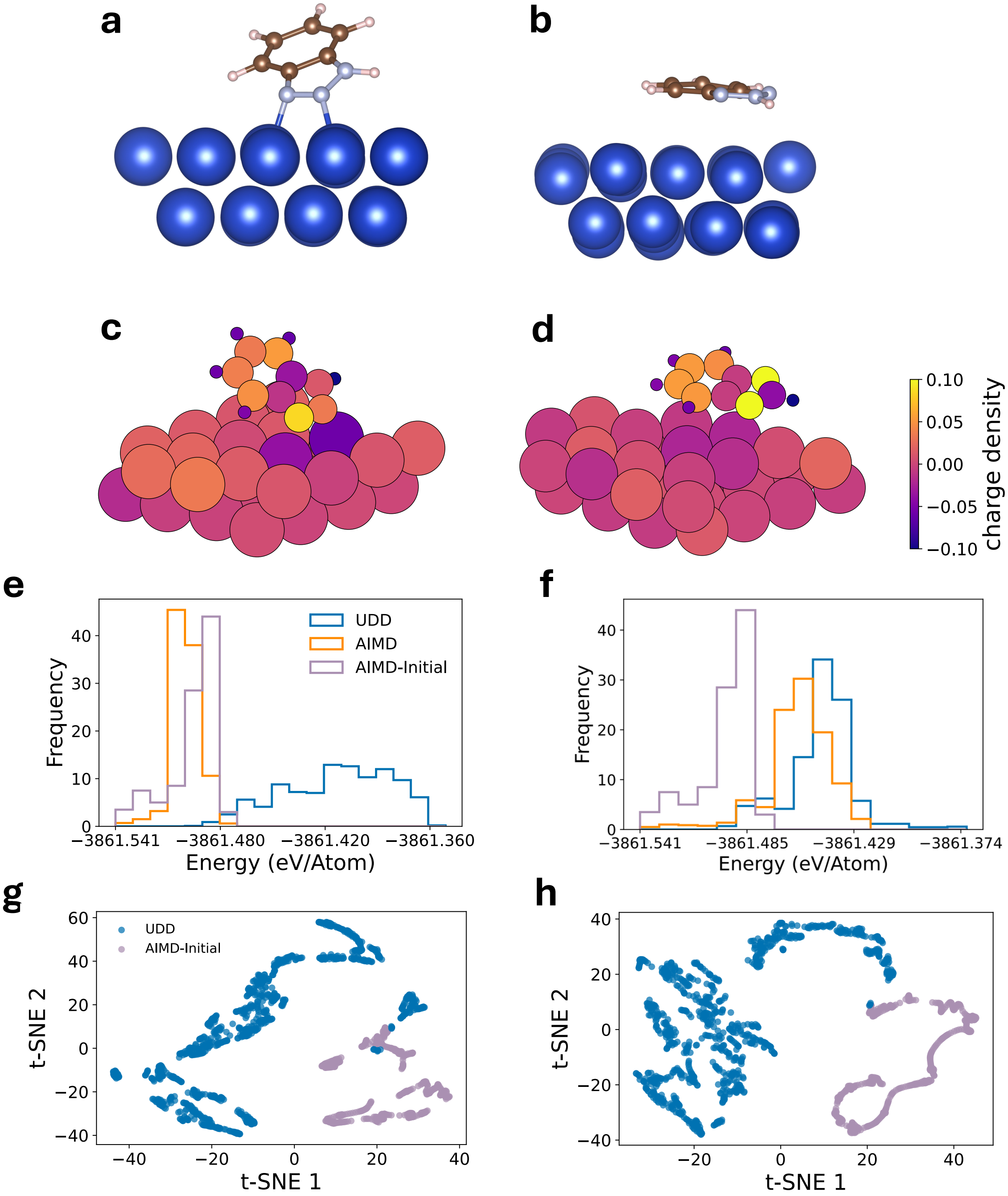


Figure S1: Configurational space sampling of BTAH on Cu(1 1 1) surface with NequIP-LR at 300 K and 700 K. (a) Chemisorbed and (b) physisorbed BTAH on Cu surface with their respective charge distribution in (c) and (d). Energy distributions from AIMD and UDD when MD simulation is run at (e) 300 K and (f) 700 K. Both share the same training data, which were generated at 300 K using AIMD. Training data and MLIP-AL-collected data projected onto the descriptor space for MD at (g) 300 K and (h) 700 K.

by simply continuing the underlying AIMD trajectory. The energy histograms in Fig. S1e and f show that UDD-AL effectively steers the simulation away from the training data at both temperatures. The continued AIMD samples configurations that largely overlap with the trajectory from which the training data were drawn, whereas UDD-AL generates a wide range of structures that are otherwise inaccessible using AIMD, so that at 300 K the UDD-AL data are markedly more diverse than the training data.

Fig. S1g and h show two-dimensional t-SNE embeddings of the structures sampled at 300 K and 700 K, respectively, together with the training data, projected onto the descriptor space of the potential. Although the energy histograms in Fig. S1e and f show partial overlap between the AIMD- and UDD-sampled data, the projections reveal that the two datasets occupy clearly separated regions in descriptor space. This indicates that structures with similar energies can nevertheless appear very different from the model's perspective, and that it is this descriptor-space novelty, not energetic diversity alone, that carries genuinely new information for training. Because the objective for this system is the exploration of configurational space rather than the prediction of a specific barrier, the diversity of the collected data is itself the relevant measure of success.

Notably, these results demonstrate that UDD-AL can drive a potential trained only on low-energy 300 K data into higher-energy regions of the PES. Such configurations are conventionally reached by running AIMD at elevated temperatures, where trajectories frequently sample unphysical or irrelevant structures. Biased low-temperature dynamics therefore offers access to high-temperature-like regions of configuration space while reducing the risk of collecting such structures. By enabling a single trajectory to cover configurations characteristic of both lower and higher temperatures, while avoiding the oversampling of near-duplicate structures, UDD-AL provides an efficient route to training long-range MLIPs and curating meaningful data for surface-adsorbate systems.

### UDD-AL without uncertainty bias

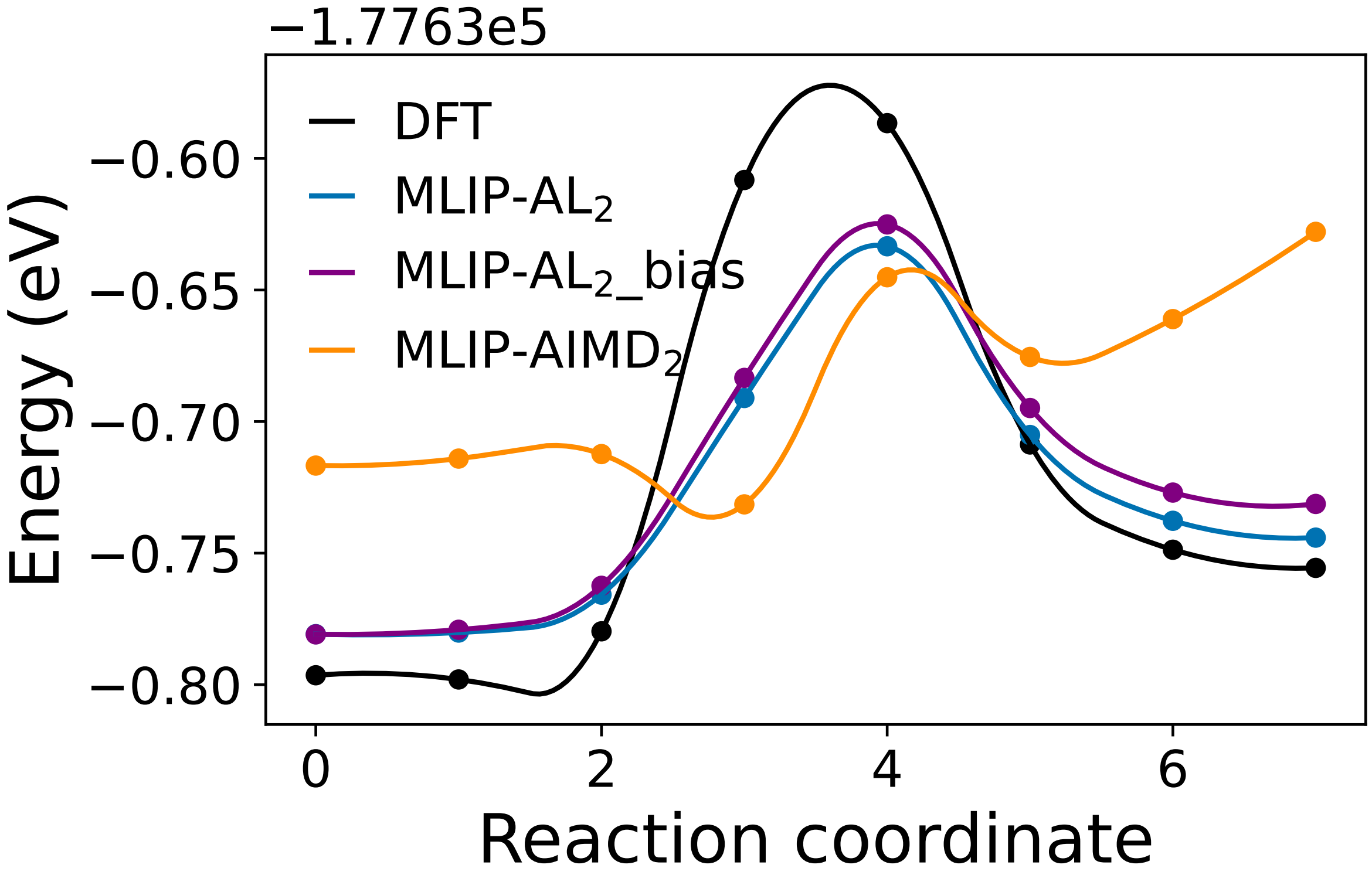


Figure S2: NEB energy profiles for the deprotonation of BTAH on Cu(1 1 1) from DFT, MLIP-AIMD$_2$, and MLIP-AL$_2$ obtained with guided UDD-AL with (MLIP-AL$_2$-bias) and without (MLIP-AL$_2$) the uncertainty bias.

## Dataset sizes

Table S1: Collected dataset sizes from pristine $Li_3OCl$ system sampling.

| Temperature | Train | UDD-AL |
| --- | --- | --- |
| 300 K | 400 | 327 |
| 500 K | 400 | 606 |
| 700 K | 400 | 614 |

## Model accuracy

Table S2: Collected dataset sizes from defective $Li_3OCl$ system sampling.

| Temperature | Train | UDD-AL |
|---|---|---|
| 300 K | 100 | 120 |
| 500 K | 100 | 120 |
| 700 K | 100 | 80 |

Table S3: Collected dataset sizes from Cu−BTAH system.

| Temperature | Train | UDD-AL | Remarks |
|---|---|---|---|
| 300 K | 400 | 1000 | - |
| 500 K | 150 | 250 | Single MD trajectory |
| 500 K | 100 | 240 | Six parallel MD trajectories |
| 700 K | 400 | 954 | Training data collected at 300 K |

Table S4: Model accuracy as a function of temperature – $Li_3OCl$ system.

| Temperature (K) | Models | Force RMSE (meV/Å) | Energy RMSE (meV/atom) |
|---|---|---|---|
| 300 | 1 | 7.55 | 0.100 |
| | 2 | 2.71 | 0.124 |
| | 3 | 2.47 | 0.034 |
| 500 | 1 | 4.39 | 0.121 |
| | 2 | 3.99 | 0.064 |
| | 3 | 2.79 | 0.060 |
| 700 | 1 | 3.43 | 0.072 |
| | 2 | 4.35 | 0.101 |
| | 3 | 2.47 | 0.036 |

Table S5: Model accuracy as a function of temperature – Cu-BTAH at 300 K.

| Temperature (K) | Models | Force RMSE (meV/Å) | Energy RMSE (meV/atom) | Charges (me) |
|---|---|---|---|---|
| 300 | 1 | 5.33 | 0.476 | 2.89 |
| | 2 | 6.21 | 0.521 | 3.92 |
| | 3 | 6.23 | 0.533 | 4.14 |

Table S6: Model accuracy for Cu-BTAH at 500 K.

| Models | Force RMSE (meV/Å) | Energy RMSE (meV/atom) | Remarks |
|---|---|---|---|
| 1 | 39.82 | 0.764 | Single MD trajectory |
| 2 | 37.21 | 3.164 | |
| 3 | 41.11 | 0.326 | |
| 1 | 32.43 | 1.052 | Six parallel MD trajectories |
| 2 | 33.10 | 2.848 | |
| 3 | 50.46 | 1.281 | |

Table S7: UDD-AL parameters.

| System | Temperature (K) | A | B | $\rho_{\text{thres}}$ | Remarks |
|---|---|---|---|---|---|
| Cu-BTAH | 300 | 4.5 | 0.005 | 0.006 | - |
| Cu-BTAH | 700 | 4.5 | 0.005 | 0.004 | Training data collected at 300 K |
| Cu-BTAH | 500 | 20 | 0.001 | 0.001 | Single MD trajectory |
| Cu-BTAH | 500 | 13.5 | 0.0001 | 0.0005 | Six parallel MD trajectories |
| $Li_3OCl$ | 300 | 20 | 0.0005 | 0.0003 | - |
| $Li_3OCl$ | 500 | 15 | 0.0005 | 0.0003 | - |
| $Li_3OCl$ | 700 | 20 | 0.0005 | 0.0005 | - |

# Additional NEB energy profiles

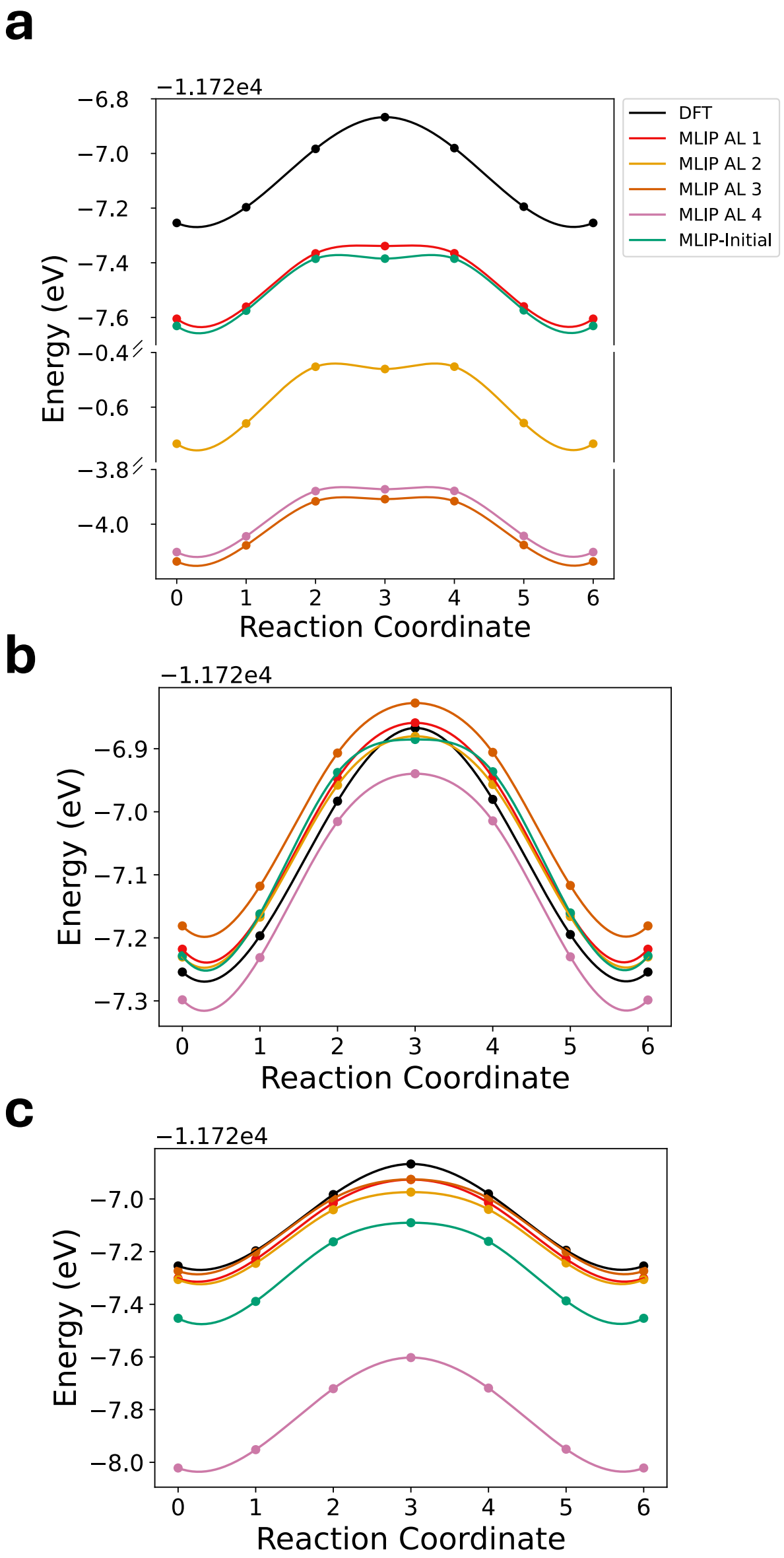


Figure S3: NEB energy profiles for $Li^+$ migration in defective $Li_3OCl$ from DFT, MLIP-Initial, and MLIP-AL$_n$ ($n = 1$–$4$) trained on pristine $Li_3OCl$ data sampled at (a) 300 K, (b) 500 K, and (c) 700 K.

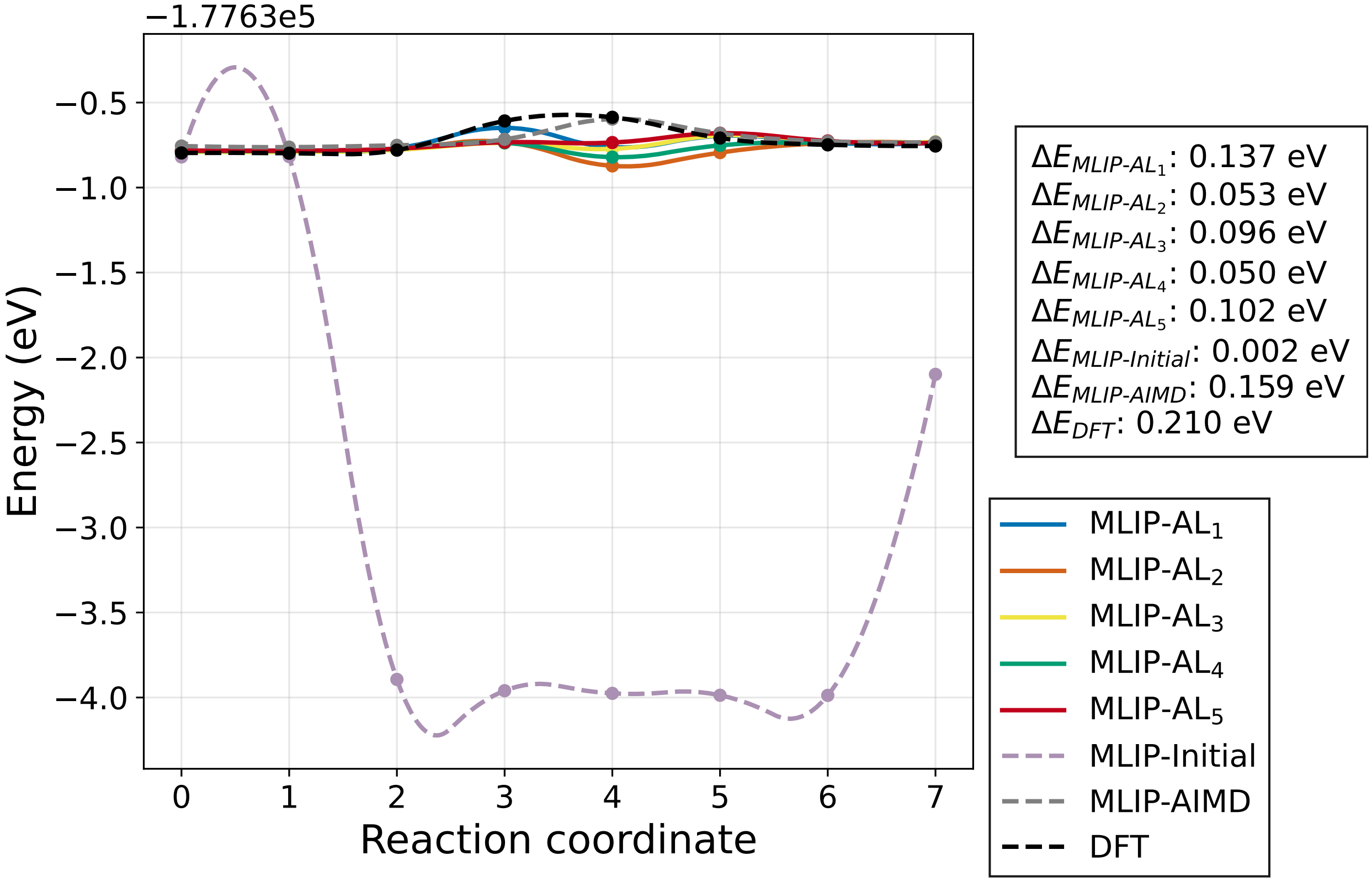


Figure S4: NEB energy profiles for the deprotonation of BTAH on Cu(1 1 1) from DFT, MLIP-Initial, MLIP-$AL_n$ ($n = 1$–$5$) obtained with unguided UDD-AL, and MLIP-$AIMD_5$, trained on data sampled at 500 K.

# Nudged elastic band calculations

NEB calculations for all MLIPs used seven images including the two endpoints for $Li_3OCl$ and eight images for BTAH on Cu(1 1 1), with endpoint structures relaxed to a force threshold of 0.03 eV/Å and the full NEB pathway relaxed to 0.05 eV/Å using a spring constant of $0.05\ \mathrm{eV/Å^2}$ without the climbing-image scheme. Reference DFT-NEB calculations used the same number of images as their corresponding MLIP-NEB calculations, with endpoint geometries converged to an energy threshold of $1.36 \times 10^{-3}$ eV and a force threshold of 0.0257 eV/Å, and the full path relaxed to a force threshold of 0.05 eV/Å, using the string method and minimum-image convention, a maximum of 300 path optimization steps, a path time step of $ds = 2.0$, Broyden optimization, and no climbing-image correction.

# Density functional theory calculations

All DFT calculations, including the NEB endpoint relaxations and AIMD simulations, were performed with Quantum ESPRESSO[2] using the PBE functional with Grimme's D3 dispersion correction and GBRV ultrasoft pseudopotentials.[3] Kinetic energy cutoffs of 40 Ry (544 eV) for the wavefunctions and 200 Ry (2721 eV) for the charge density were used, with Marzari–Vanderbilt smearing[4] of 0.01 Ry (0.136 eV) and an SCF convergence threshold of $10^{-8}$ Ry. The Brillouin zone was sampled with an $8 \times 8 \times 8$ $k$-point grid for the 40-atom $Li_3OCl$ supercell, with symmetry disabled, and an $8 \times 8 \times 1$ grid for the 46-atom BTAH/Cu(1 1 1) slab, for which a dipole correction was applied along the surface normal. Geometry relaxations used the BFGS algorithm with energy and force convergence thresholds of $10^{-4}$ Ry ($1.36 \times 10^{-3}$ eV) and $10^{-3}$ Ry/bohr (0.0257 eV/Å), respectively. AIMD simulations were integrated with the Verlet algorithm using a time step of 0.968 fs, with the temperature controlled by velocity rescaling at every step.


\end{document}